%% file: main.tex
\documentclass[sigconf,nonacm]{acmart}

\usepackage{preamble}

\usepackage{balance} 

\title[Micro Reviews]{Micro Reviews: The Value of Weak Estimators for Peer Review}

\author{Ben Armstrong}
\affiliation{
  \institution{Tulane University}
  \city{New Orleans}
  \country{United States}}
\email{barmstrong@tulane.edu}

\author{Harper Lyon}
\affiliation{
  \institution{Tulane University}
  \city{New Orleans}
  \country{United States}}
\email{hlyon@tulane.edu}

\author{Nicholas Mattei}
\affiliation{
  \institution{Tulane University}
  \city{New Orleans}
  \country{United States}}
\email{nmattei@tulane.edu}

\begin{abstract}
In response to rapidly growing submission volumes, many venues have recently begun experiments of new approaches to peer review. In this paper we propose micro reviews, an alternative to traditional bidding in which each reviewer's reaction to an abstract is a weak estimate of overall paper quality, conditioned on the abstract being accurate. Drawing on theories of noisy estimators such as the Condorcet Jury Theorem and Spearman-Brown prediction formula, micro reviews capture judgments that reviewers already form while bidding but which are normally discarded. Each micro reviewer rates the quality of several submissions based on factors such as relevance and personal interest, in addition to stating their ability to review the papers. Micro reviewers also provide notes used to guide full reviewers. Full reviews then rate how accurately the abstract represents the paper. We analyze a real-world deployment with over 50 submissions and 300 micro reviews. Micro reviews correlate positively with scores given by full reviewers, and this signal is strongest on papers whose abstracts are deemed accurate. Respondents to a post-event survey favoured micro reviews as a bidding replacement. We discuss recommendations for future use of micro reviews, questions for theoretical analysis, and how this concept can allow for grounded use of language models in review.
\end{abstract}


\begin{document}




\maketitle 


\input{body}



\bibliographystyle{ACM-Reference-Format} 
\bibliography{refs}

\clearpage

\appendix
\crefalias{section}{appendix}
\input{appendices/appendix_main}


\end{document}

%% file: body.tex
\section{Introduction}

Paper reviewing procedures face many challenges as the rise of language models dramatically increases the number of submissions at major conferences, review collusion increases, and demands on reviews grow ever larger \cite{shah2022challenges}.
This paper addresses an information loss in a typical reviewing process: the bidding process. During bidding, reviewers regularly read many paper abstracts and express their interest in reviewing the paper. During this period, reviewers are likely to form opinions about the paper based on the quality and contents of the abstract. However, these opinions are lost entirely should a reviewer not be assigned to a paper. We formulate a simple hypothesis based on this observation: 
\textit{``Minor changes to bidding procedures can preserve additional information which is beneficial for use in later stages of reviewing.''}

We use open data to explore a recent experiment at the Games, Agents, and Incentives Workshop (GAIW) at AAMAS 2026 which aimed to reduce this loss of information through three minor changes: First, authors were required to use a structured abstract format. This standardized the type and amount of information reported in each abstract, aimed at improving the ability of reviewers to judge the paper as a whole based on the abstract. Second, the traditional bidding phase was replaced with a short questionnaire, or ``micro review,'' about a reviewer's opinion of the paper based on abstract quality. Finally, during full reviews of the entire paper, reviewers are asked to rate the accuracy of the abstract as representative of the entire paper.

We demonstrate that this procedure serves as a valid replacement for the traditional bidding process and suggest modifications to the procedure which will strengthen future results. We argue for the following advantages of micro reviews, some of which have been observed in other non-traditional bidding processes \cite{merrifield2009telescope}.

\noindent
\textbf{Diverse Estimates of Interest.} Micro reviews can be assigned to reviewers from many fields to gauge widespread interest in particular domains and collect feedback from more diverse reviewers.

\noindent
\textbf{Additional Signals.} The process elicits a greater total volume of feedback about each paper which, combined with full review abstract ratings, allow greater clarity about the quality of the paper.

\noindent
\textbf{Review Guidance and Author Feedback.} Text responses in micro reviews also prove useful by identifying important claims in papers, thereby guiding reviewer attention to critical aspects of the paper.

The focus of this experiment was on assessing the potential benefits of micro reviews as an \emph{alternative to a traditional bidding process}, rather than replacing the overall review process. To that end we propose the following questions derived from our initial hypothesis:


\begin{description}[itemsep=1pt]
\item[RQ1.] How many micro reviewers are needed to replace a full reviewer? 
\item[RQ2.] How does abstract accuracy impact the usefulness of micro reviews? 
\item[RQ3.] Do participants value the micro review process? 
\item[RQ4.] How should future micro review procedures be updated? 
\end{description}

The remainder of this paper details the experiment itself, the collected data, and subsequent analyses. \Cref{sec:experiment_procedure} outlines the micro review process used at GAIW 2026.
\Cref{sec:data} details the basic raw data collected during the review process.
\Cref{sec:analysis} presents an initial analysis of the review data and a survey performed after the review process. In \Cref{sec:model} we propose a formal model to compare the information captured by micro reviews with full reviews.
In \Cref{sec:relatedwork} we discuss some of the recent challenges to peer review procedures, and associated work addressing these challenges in.
Finally, in \Cref{sec:conclusion} we discuss practical recommendations for using micro reviews in future settings and how the process might interact with practical concerns around modern review settings such as collusion rings or AI reviewers. The reviews used in our analyses are publicly available on the OpenReview platform.\footnote{Review Data: \url{https://openreview.net/group?id=ifaamas.org/AAMAS/2026/Workshop/GAIW}. We also report on data from a survey sent to workshop participants which was obtained through private correspondence and is not publicly available.}

\section{Micro Review Procedure}
\label{sec:experiment_procedure}

The GAIW workshop used two phases: micro reviews, followed by full reviews. The workshop received 53 submissions, each of which received either 5 or 6 micro reviews and 2 full reviews (a single paper received 3 full reviews). \Cref{appendix:microreview_form} includes additional details on all submission and review forms.

\subsection{Paper Submission and Structured Abstract}

Micro reviewers could access only the abstract of their assigned papers. In order to minimize confounding effects from differences in abstract style authors were required to use a structured abstract format, as has become common in several fields.\footnote{The Journal of Artificial Intelligence Research (JAIR) has recently started requiring structured abstracts of the same format as part of their reproducibility and transparency initiatives, \url{https://www.jair.org/index.php/jair/about/submissions}. This structure follows structured abstracts required in other fields, e.g., medicine and public health.} Abstracts contained 5 sections: \textbf{(1)} Background, \textbf{(2)} Objectives/Research Questions, \textbf{(3)} Methods, \textbf{(4)} Results, and \textbf{(5)} Conclusions.

\subsection{Micro Review Phase}


Each of the 53 micro reviewers was assigned 6 papers using OpenReview's Randomized matching algorithm \cite{jecmen2020mitigating}. $2$ micro reviewers provided no reviews; 41 papers received 6 micro reviews while 12 received 5 micro reviews. Micro reviewers saw only the structured abstract and answered 8 mandatory fixed-choice questions with 5 possible responses: $\{-2, -1, 0, 1, 2\}$ and one text-based question:

\setlength{\columnsep}{-40pt}
\begin{multicols}{2}
\begin{enumerate}
    \item Interest
    \item Motivation
    \item Methods
    \item Strength
    \item Quality Score
    \item Score of other Micro Reviewers
    \item Score of Full Reviewers
    \item Ability to Review
    \item Notes for Full Reviewer
\end{enumerate}

\end{multicols}

\subsection{Full Review Phase}

Full reviews consisted of three fields. Reviewers were asked to review the paper (text), provide a score for the paper (numeric), and rate the accuracy of the paper's abstract (numeric).
%
%
Each paper was assigned 2 full reviewers chosen from the pool of 6 micro reviewers for the paper. Full reviewers were assigned using each micro review's `Ability to Review' score as input to the MinMaxSolver assignment algorithm from OpenReview. An additional 15 reviews were assigned to replace missing reviews.


\subsection{Paper Decisions}

The GAIW workshop was allocated one full day at the AAMAS conference. The constraint on time was a primary factor in decisions around how many papers to allocate. In order to increase the number of suitably high quality papers which could be accepted, there were three possible outcomes for a paper: Short talk (5 minutes), Long talk (15 minutes), or Reject. 13 papers were rejected, 30 were accepted for Short talks, and 10 were accepted for Long talks.

\subsection{Satisfaction Survey}

After all reviews had been completed and decisions had been released, organizers sent a survey to paper authors and reviewers. The complete survey, shown in \Cref{appendix:microreview_form}, asked 6 multiple choice questions and 3 text-response questions with the goal of gauging the satisfaction of authors and reviewers with this process. As the survey was anonymous, identity verification was not possible; among 20 respondents 16 self-identified as reviewers and 8 self-identified as authors (in general, many reviewers are also authors).

\section{Overview of Review Data}
\label{sec:data}

\subsection{Micro Review Score Distributions}


\begin{figure}[tbp]
    \centering
    \includegraphics[width=\linewidth]{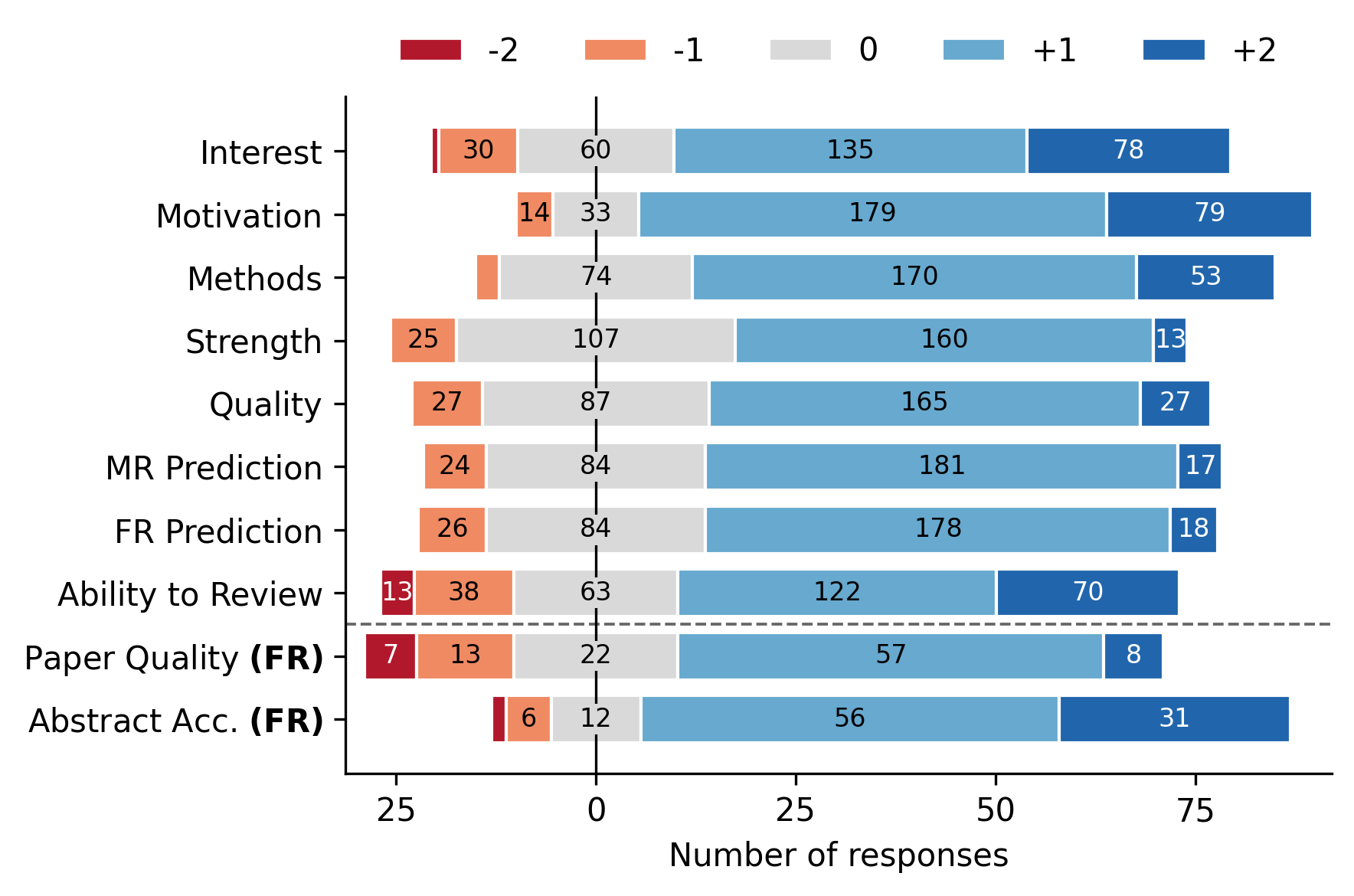}
    \caption{Distribution of scores for (top, $n=306$) micro review and (bottom, $n=107$) full review questions. In both cases scores are generally more positive than negative. Most differentiation on scores appears on \textit{Ability to Review} and \textit{Paper Quality} questions.
    }
    \label{fig:all_review_scores}
\end{figure}

The distribution of scores from each micro reviewer is shown in \Cref{fig:all_review_scores}. Reviewers are generally positive and provide responses at a similar scale in most cases. Very few micro reviews give highly negative scores and most scores were slightly positive.
In \Cref{appendix:additional_plots} we show additional plots visualizing all scores given to each paper \Cref{fig:score_by_paper} and all scores given by each micro reviewer \Cref{fig:score_by_reviewer}. Most scores are positive but some reviewers and some papers stand out as more distinct at a glance.



\subsection{Time Between Micro Reviews}
\label{sec:mr_time}



\begin{figure}[tbp]
    \includegraphics[width=\linewidth]{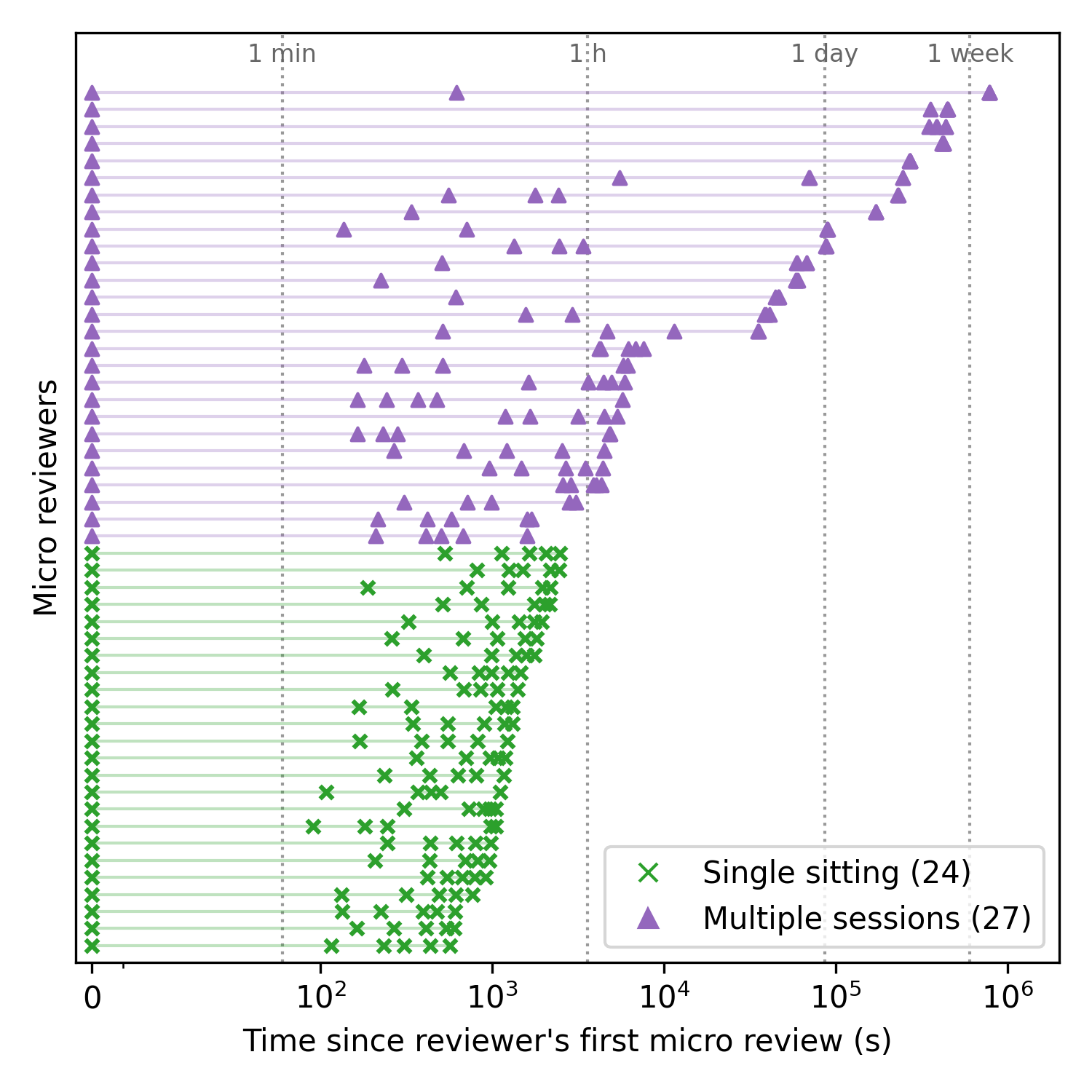}
    \caption{
    Time between each consecutive micro review submissions for each individual micro reviewer. Reviewers are said to have completed their reviews in a single session if all their reviews are submitted within 15 minutes of their most recent prior review. Across all micro reviews, the median time between submissions is 325 seconds.
    }
    \label{fig:microreview_sessions}
\end{figure}

An important component of the micro review process is the number of micro reviews assigned per person. Organizers estimated that assigning $6$ micro reviews per reviewer would be, at most, the time burden of a single additional full review. While we cannot directly measure the time required to complete a micro review, we can report the difference between \textit{consecutive} micro review submissions by each reviewer on the hypothesis that many reviewers will complete some or all of their micro reviews in a single sitting.

For each micro reviewer wea measure the difference in time between their first micro review submission and second micro review submission, the difference between their second micro review submission and third, etc. This results in 5 measurements for each of 51 reviewers. We visualize these time differences in  \Cref{fig:microreview_sessions}. Reviewers are labelled based on an estimate of whether they completed all their reviews in a single session or not. We (somewhat arbitrarily) fix a maximum gap at 15 minutes. All reviewers who complete all their micro reviews with no gap between consecutive reviews of more than 15 minutes is said to have completed them all in one session. This group captured nearly half of the reviewers.

Organizers suggested to reviewers that a micro review should take approximately 5 minutes. In the data we find that \textit{the median time elapsing between micro reviews is 325 seconds}. That number does not account for the fact that many reviewers certainly took breaks in between writing some micro reviews so the estimate of 5 minutes per micro review appears reasonably accurate.

\section{Exploratory Data Analysis}
\label{sec:analysis}

\subsection{Identifying Redundant Questions}

The micro review form asked several questions across a variety of dimensions. As micro reviewers had access to very limited information we first aim to identify whether responses were vastly different across questions on the micro review form.



\begin{table}[tbp]
\centering
\resizebox{\linewidth}{!}{%

\begin{tabular}{lccccccc}
\toprule
 & \rotatebox{90}{\textbf{Interest}} & \rotatebox{90}{\textbf{Motivation}} & \rotatebox{90}{\textbf{Methods}} & \rotatebox{90}{\textbf{Strength}} & \rotatebox{90}{\textbf{Quality}} & \rotatebox{90}{\textbf{MR Prediction}} & \rotatebox{90}{\textbf{FR Prediction}} \\
\midrule
\textbf{Motivation} & $0.47$ & -- & -- & -- & -- & -- & -- \\
\textbf{Methods} & $0.34$ & $0.46$ & -- & -- & -- & -- & -- \\
\textbf{Strength} & $0.48$ & $0.46$ & $0.43$ & -- & -- & -- & -- \\
\textbf{Quality} & $0.55$ & $0.53$ & $0.54$ & $0.64$ & -- & -- & -- \\
\textbf{MR Prediction} & $0.41$ & $0.49$ & $0.49$ & $0.60$ & $0.74$ & -- & -- \\
\textbf{FR Prediction} & $0.50$ & $0.46$ & $0.45$ & $0.57$ & $0.78$ & $0.78$ & -- \\
\textbf{Ability to Review} & $0.50$ & $0.24$ & $0.24$ & $0.27$ & $0.24$ & $0.18$ & $0.19$ \\
\bottomrule
\end{tabular}
}
\caption{
Spearman rank correlation between answers to each pair of micro review questions across all micro reviews.
Values range from -1 to +1: +1 means that when a reviewer gave one question a high answer they are likely to have also given the other a high answer; 0 means the answers are unrelated; and negative values indicate values move in opposite directions.
All results significant with $p < 0.01$.
}
\label{tab:mr_correlation_test}
\end{table}

We calculate the Spearman rank correlation between each pair of micro review questions. \Cref{tab:mr_correlation_test} shows that most questions provide similar, but non-identical information. Highly correlated questions such as \textit{Quality}, \textit{MR Prediction}, and \textit{FR Prediction} provide little diversity of information but other questions are more varied. \textit{Ability to Review} in particular is most distinct from other scores; micro reviewers may have understood that this question was most likely to directly affect their future assignments.

These questions can begin to guide part of our response to \textbf{RQ4}. By identifying the questions which provide little additional information we can determine which questions ought to be included in future iterations of micro reviewing.

\subsection{Micro Review Questions and Paper Quality}

The primary goal of micro reviews is to aggregate many weak signals into some joint message which informs about the true quality of the paper. To that end, we explore the basic question: \textit{Do aggregate micro review paper scores correlate with full review scores?} We measure the correlation of individual micro reviews with full reviews, and the correlation of mean micro review scores with full reviews. This allows us to see how (or if) the strength of correlation increases when we aggregate micro reviews.

We can also identify correlation between micro reviews and the acceptance decision for a paper. GAIW organizers noted that paper decisions were primarily based on full review scores using their own judgements of quality and relevance to make decisions among similarly scored papers. Thus, a correlation between micro review scores and paper outcome also indicates that micro reviews provide a signal considered useful by workshop organizers.

To measure this correlation we use a cluster bootstrapping approach~\cite{efron1994introduction,cameron2008bootstrap}. Cluster bootstrapping is used to estimate a distribution when given a set of several related observations about each item in the distribution.
Here we treat the set of micro reviews for each single paper as observations about that paper. Papers and their micro reviews are selected uniformly at random with replacement to form a dataset of 53 papers (the size of our true setting). We measure the Spearman rank correlation between micro review scores and full review quality scores, treating each micro review question separately. This process is repeated 2000 times to form a bootstrapped set of observations about the range of correlation between reviews from which we report on the mean Spearman correlation across all samples. In this analysis we exclude micro reviews from reviewers who provided full reviews. We compare individual and mean micro review scores with the mean quality score provided by both full reviewers.

\begin{figure*}[tbp]
    \centering
    \includegraphics[width=.9\linewidth]{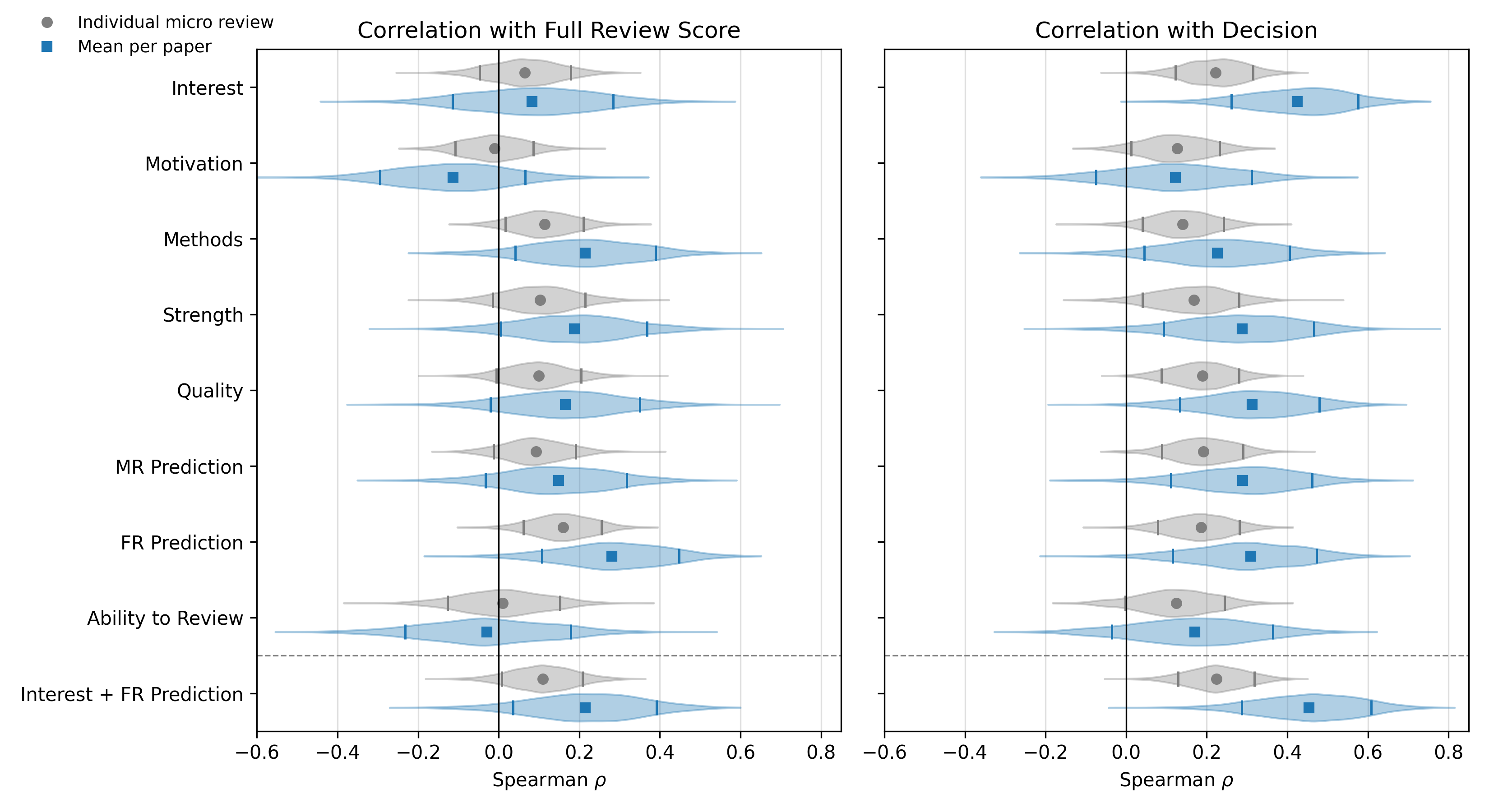}
    \caption{Distribution of Spearman correlation across 2000 bootstrapped samples for each micro review question. Bars capture $80\%$ of computed $\rho$ values and markers show the mean $\rho$ across all bootstrapped samples.}
    \label{fig:violin_validity}
\end{figure*}

In \Cref{fig:violin_validity} we show one subplot with correlation on full reviews and another for correlation on paper decisions. Decisions of \textit{Accept (full)}, \textit{Accept (short)}, and \textit{Reject} are valued as $2$, $1$, and $0$ respectively. We see that most micro review questions are weakly correlated with better scores and outcomes but not significantly so. The correlation also moderately increases when we consider the mean score on each question. Unsurprisingly, higher scores from micro reviews broadly indicate higher scores on full reviews and better decisions.

The two questions with most significant correlations are \textit{Interest} and \textit{Prediction of Full Review Score}. When comparing individual micro review scores to full review scores, the FR Prediction question is significantly correlated with full review scores ($p = 0.038$) and across bootstrapped samples has a mean $\rho = 0.16$. This increases to $\rho = 0.28$ when we compare mean micro review scores. 

Correlation with interest score is strongest when we consider paper decisions. This suggests the possibility that micro reviewer data on this question (which essentially amounts to a survey of interest among potential workshop audience members) may have been used as a factor in decision-making. We see our strongest correlation of $\rho = 0.45$ ($p = 0.004$) with decision when we consider the mean of scores across Interest and FR Prediction. Ultimately these results support a response to \textbf{RQ4} in identifying which questions are most correlated with outcomes from later stages in the process.

\subsection{Effects of Abstract Accuracy}

While we find that the complete set of micro review scores does correlate with full review scores, we also have as a core hypothesis that more accurate abstracts will allow micro reviews to provide more information about full review scores. If a paper receives low abstract accuracy scores the micro review scores should, intuitively, be less informative about the paper itself.

We explore this hypothesis by dividing papers into two groups based on abstract accuracy. We flag papers as having inaccurate abstracts if they receive a \textit{single} negative abstract accuracy score in their full reviews. This results in $8$ papers with inaccurate abstracts, and $45$ papers which received entirely non-negative abstract scores. 
Previously we found that the micro review prediction of full review score had the most correlation with actual full review quality score (this holds even when excluding the micro reviews provided by the full reviews). Based on that we show the mean \textit{FR Prediction} score for all papers, split by paper decision, and the mean full review \textit{Quality} score in \Cref{tab:scores_by_abstract_accuracy}. While sample sizes are small (only 8 papers deemed to have an inaccurate abstract) we see that there is a clear distinction between groups of papers. On papers with inaccurate abstracts there is no clear correlation between micro reviews and either full reviews or decisions (in both cases, Spearman correlation gives a $p$-value $> 0.95$). On the other hand, micro reviews with accurate abstracts are positively related to full review score ($\rho = 0.18$) and to decision ($\rho = 0.34$) both with $p=0.03$.

\begin{figure}[tbp]
    \centering
    \includegraphics[width=\linewidth]{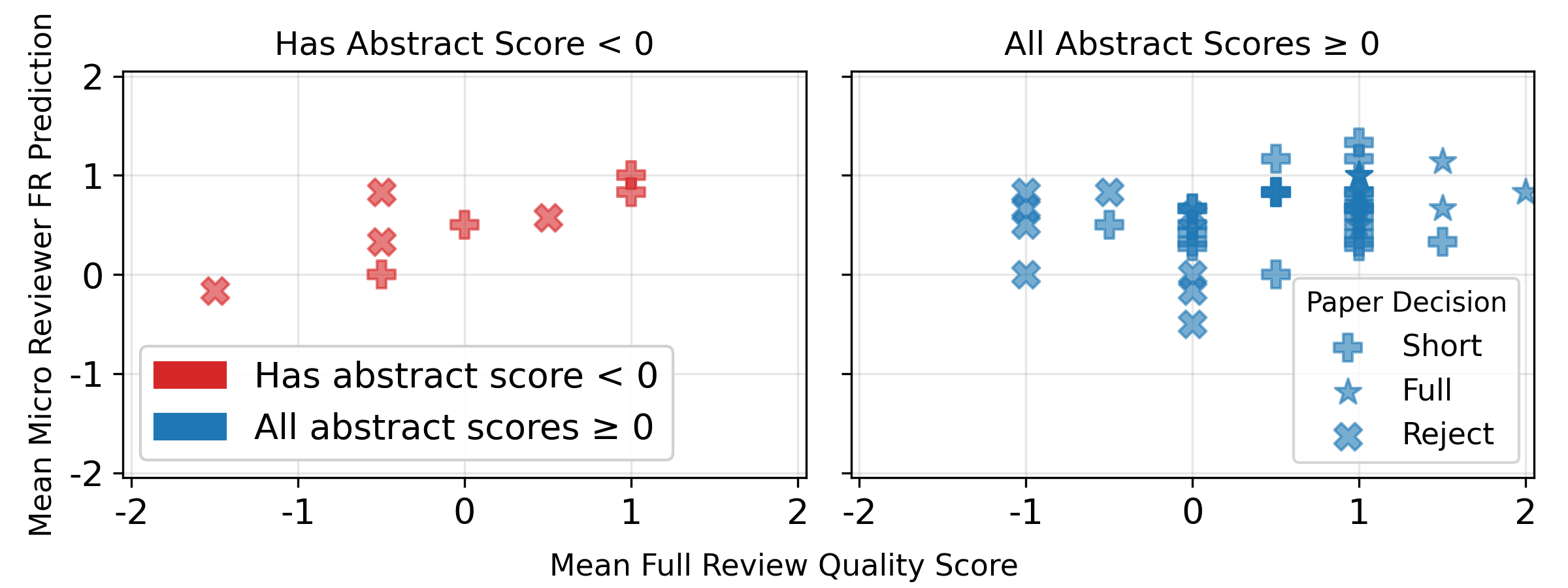}
    \caption{Mean micro and full review score for each paper. Red papers received a negative value for abstract accuracy while blue papers did not. Marker indicates the paper acceptance decision.
    }
    \label{fig:mean_score_fr_and_mr}
\end{figure}

Additionally, we visualize the micro review \textit{FR Prediction} and full review \textit{Quality} scores on both groups of papers in \Cref{fig:mean_score_fr_and_mr}. 
Some observations make takeaway messages clear:

\begin{itemize}
    \item When abstracts are considered less accurate, micro review scores are less informative.
    \item A poor abstract accuracy score is loosely related with a rejection but does not entirely decide a paper's fate. Of the $8$ papers flagged as inaccurate, $4$ were accepted for a short talk while the other $4$ were rejected.
\end{itemize}

This first point is key to our hypothesis: When abstracts are considered accurate, micro review \textit{FR Prediction} scores clearly 
correlate with the paper acceptance decisions and the full scores. When abstracts are less accurate, this difference becomes much less clear. This data provides a response to our \textbf{RQ2} and suggests strongly that \textit{abstract accuracy scores change how we should value micro reviews}.

\begin{table}[tbp]
    \centering
    \setlength{\tabcolsep}{3pt}
    \begin{subtable}[t]{0.60\linewidth}
        \centering
        \begin{tabular}{@{}lccc@{}}
            \toprule
            \textbf{Decision} & \textbf{Micro} & \textbf{Full} & \textbf{\# Papers} \\ \midrule
            Reject            & 0.450          & -0.500        & 4                  \\
            Short             & 0.521          & 0.375         & 4                  \\
            Long              & -              & -             & -                  \\ \bottomrule
        \end{tabular}
        \caption{Inaccurate Abstract}
        \label{tab:scores_inaccurate}
    \end{subtable}
    \hfill
    \begin{subtable}[t]{0.39\linewidth}
        \centering
        \begin{tabular}{@{}ccc@{}}
            \toprule
            \textbf{Micro} & \textbf{Full} & \textbf{\# Papers} \\ \midrule
            0.296          & -0.500        & 9                  \\
            0.615          & 0.615         & 26                 \\
            0.785          & 1.200         & 10                 \\ \bottomrule
        \end{tabular}
        \caption{Accurate Abstract}
        \label{tab:scores_accurate}
    \end{subtable}
    \caption{Mean micro \textit{FR Prediction} and mean full \textit{Quality} scores for each decision, for papers
    which had (a) at least one negative score or (b) entirely non-negative scores on full review \textit{Abstract Accuracy}.}
    \label{tab:scores_by_abstract_accuracy}
\end{table}

\subsection{Micro Reviewer Score Predictions}

\begin{table}[tbp]
    \centering
\begin{tabular}{@{}llcc@{}}
\toprule
\textbf{Target} & \textbf{Question} & $\boldsymbol{\rho}$ & $p$-value \\
\midrule
Other MR Quality & Own Quality & $0.13$ & $0.300$ \\
 & MR Prediction & $0.16$ & $0.120$ \\
 & FR Prediction & $0.11$ & $0.300$ \\
\midrule
Mean FR Quality & Own Quality & $0.10$ & $0.280$ \\
 & MR Prediction & $0.09$ & $0.200$ \\
 & FR Prediction & $0.16$ & $0.060$ \\
\bottomrule
\end{tabular}
    \caption{Spearman's $\rho$ correlation on 2000 bootstrapped samples with corresponding $p$-values. (top) Three fields of each micro review (\textit{Quality}, \textit{MR Prediction}, \textit{FR Prediction}) are compared with the \textit{Quality} score given by each other micro review. (bottom) The same fields are compared with the mean of each paper's full review \textit{Quality} score. In both sets of comparisons, the relevant prediction field is the most related to the actual value.}
    \label{tab:prediction_table}
\end{table}

We have already seen that the micro review prediction questions are more informative about full review scores than are other micro review questions. However, micro reviewers also made other predictions: about the score other micro reviewers will give. We now directly explore the effectiveness of micro review predictions.

We perform another bootstrap analysis, using a similar procedure as before. We sample 2000 sets of 53 papers, keeping all micro reviews for a single paper. We compare micro reviewers only to data provided by other micro or full reviewers, not their own data (i.e., the micro review of one reviewer is not compared with the full reviewer who provided the micro review). On each set of papers we compute Spearman's $\rho$ correlation and report the mean $\rho$ in \Cref{tab:prediction_table}. While $p$-values suggest that results are only mildly significant we see that micro reviewers manage to achieve some accuracy in their predictions! The table shows first that the micro review question most correlated with other micro review scores is, in fact, the prediction of other micro review scores. Similarly the micro review question most closely related with mean full review quality is the micro review prediction about full review quality.

\subsection{Satisfaction Survey}
\label{sec:survey}

\begin{figure}[tbp]
    \centering
    \includegraphics[width=\linewidth]{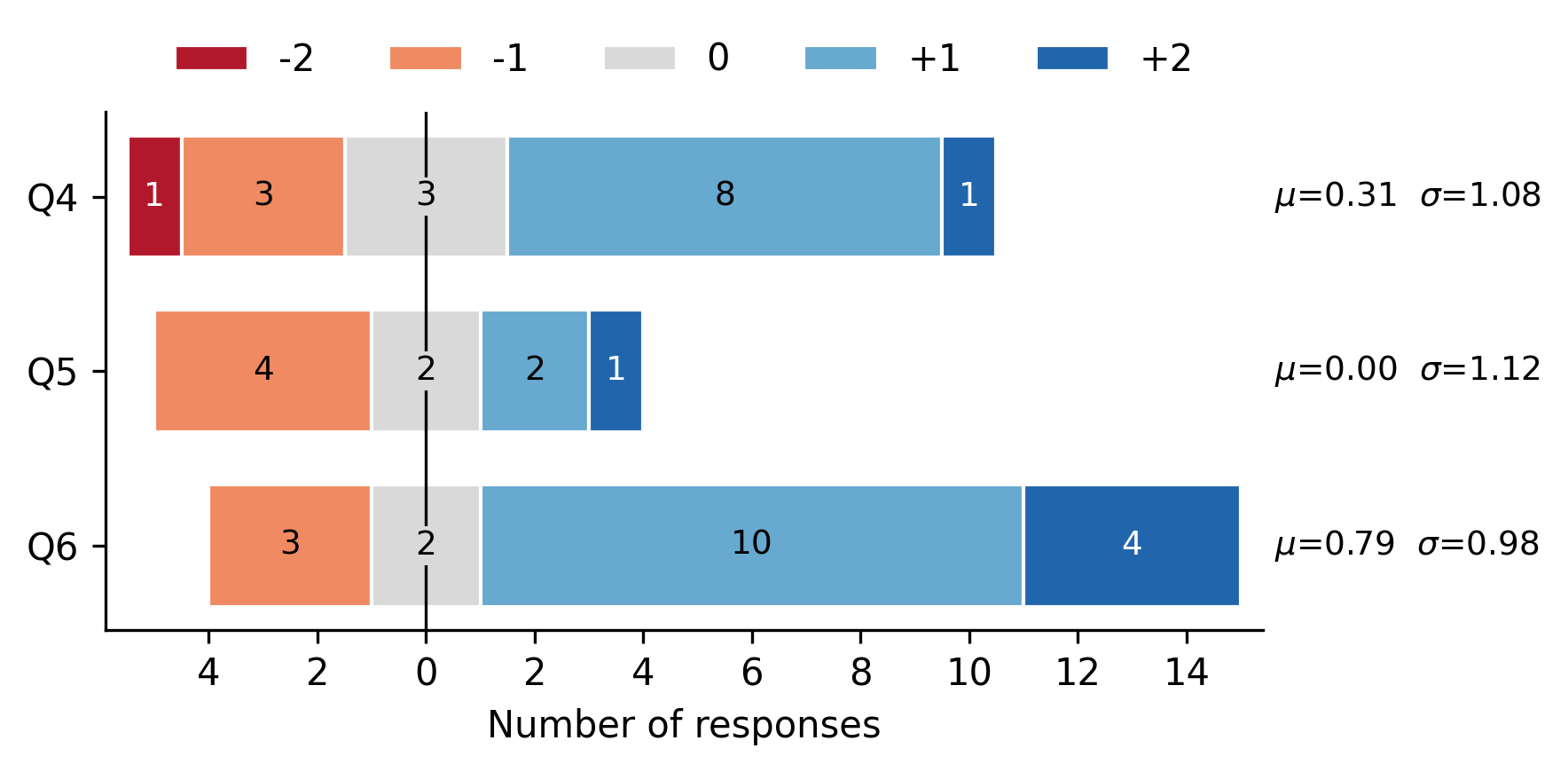}
    \caption{Number of responses to each numeric question in post-review survey. \textit{Q4} asks whether full reviewers liked micro reviews; \textit{Q5} asks whether authors liked micro reviews; \textit{Q6} asks whether respondents think micro reviews could replace bidding.}
    \label{fig:survey_scores}
\end{figure}

After all reviews and paper decisions had been released, organizers sent a survey to all authors and reviewers. The full survey questions and an overview of the response data are shown in \Cref{tab:survey_overview}. We omit the full text responses to not reduce anonymity of responders and discuss all results below. The full distributions of responses to each numeric question are outlined in \Cref{fig:survey_scores}. 



The responses show widespread agreement that standard bidding processes can be improved using micro reviews.
These responses also provide direct feedback to \textbf{RQ3}, which asks whether participants value the micro review process. On this, we see a difference between authors and reviewers. Authors have mixed opinions about micro reviews and their mean rating of micro reviews is $0$. On the other hand, full reviewers gave a mean score of $0.31$ and exhibited a preference for the information provided by micro reviews.

The provided text responses broadly deepen these conclusions and provide additional thoughts: An author mentioned appreciation of the structured abstract, and multiple respondents expressed a cautious optimism, noting the importance of not making acceptance decisions based on the abstract. Ultimately, this survey suggests that reviewers found some benefit from micro reviews as an alternative to bidding and an aid for their full review process despite the micro reviews providing minimal benefit to authors.

\section{Model of Information Gain from Micro Reviews}
\label{sec:model}

We originally described the motivation behind micro reviews as based on the theory of weak estimators, akin to the Condorcet Jury Theorem~\cite{condorcet1785essai,young1988condorcet} and ensemble learning~\cite{polikar2012ensemble}: the observation that aggregating many weakly informative judgements into a single decision can result in decisions which outperform any single individual. However, a core tenet underlying much work based on Condorcet's Jury Theorem is independence of participants. While micro reviewers make score recommendations using their independent judgement, these can ultimately be viewed as making judgements about the full paper conditioned on a shared piece of evidence -- the paper abstract. Jury Theorem extensions exist which aim to remove the effects of dependence among voters~\cite{ladha1992condorcet}; we propose that another model may provide a more natural format for capturing the micro review setting.

The Spearman-Brown prediction formula gives a principled way to quantify how well aggregate micro reviews track the score of a full reviewer, and how this changes with the number of micro reviewers~\cite{spearman1910correlation,brown1910some,lord2008statistical}. The model considers a single micro review form question at a time and assumes that each micro review score is composed of some shared component reflecting the total information about the full paper that the abstract contains and some noise term which is independent across all reviewers. Formally, fix a single question and for some paper $i$ let $X_{ij}$ be the response of micro reviewer $j$. We decompose this into two terms

\begin{equation}
    X_{ij} = A_i + \varepsilon_{ij},
\end{equation}

where $A_i$ is the impression about the full paper as given by the abstract, which is shared across all micro reviewers, and $\varepsilon_{ij}$ is a noisy error term unique to reviewer $j$ on paper $i$. We assume that, across all papers, $\mathbb{E}[\varepsilon_{ij}] = 0$ and $\mathrm{Var}(\varepsilon_{ij}) = \sigma^2_\varepsilon$ and that errors are independent of other reviewers, papers, and $A_i$. These assumptions are made plausible by random assignment of reviewers to papers during micro review assignments.

The expected correlation between two microreviewers of the same abstract is the intraclass correlation $\rho = \sigma^2_A / (\sigma^2_A + \sigma^2_\varepsilon)$. We model a single full review score on a paper $i$ as $Y_i$, an independent criterion against which we compare micro review scores\footnote{Full reviewers also provided micro reviews on the same paper. Through this model we omit the comparison of these potentially correlated reviews; a micro review from reviewer $j$ is never compared with a full review from reviewer $j$.}. $Y_i$ is the score of a single full review on paper $i$; as we do not make use of any reviewer identity (except to avoid comparison between two reviews from the same author) we assume all reviews are exchangeable and reviewer identity is unimportant. This model choice allows for comparing correlation between micro reviews and a full review against the correlation between multiple full reviews.

We denote the Pearson correlation between a single micro review and a single full review as $r_1 = \mathrm{corr}(X_{ij}, Y_i)$. Generally, $r_k$ is the correlation between the mean score across $k$ micro reviews (denoted $\bar{X}^{(k)}_i$) and the score of a full review. Then we have,

\begin{equation}
    r_k \;=\; \mathrm{corr}\big(\bar{X}^{(k)}_i, Y_i\big) \;=\; r_1 \sqrt{\frac{k}{1 + (k-1)\rho}}.
    \label{eq:spearman_brown}
\end{equation}

This formulation allows the following observations: 
First, when $\rho < 1$, correlation between micro reviews and a full review will increase as additional micro reviewers are added. This is largest when individual responses are less correlated (low $\rho$).
Second, we recover the true correlation between the latent quality of the abstract and the full review when we have a large number of micro reviewers. That is, $r_k \to \nicefrac{r_1}{\sqrt{\rho}} = \mathrm{corr}(A_i, Y_i)$ as $k \to \infty$. Unlike the Condorcet Jury Theorem, this setting gives an upper bound on the benefit that can be achieved by increasing the number of estimators. The quantity $\nicefrac{r_1}{\sqrt{\rho}}$ can be thought of as the total amount of information in the abstract. This is a natural result of the setting for two reasons: micro reviewers receive a strict subset of information available to the full reviewer so they are inherently limited in its correlation with the full review. As well, full reviewers themselves are also noisy estimators of the true quality of the paper and are not perfectly correlated with each other.

Finally, if we say that $r_{FF} = \mathrm{corr}(Y_i^{\vphantom{'}}, Y_i')$ denotes the correlation between two full reviewers of the same paper, the Spearman-Brown formula gives a number of micro reviews needed to predict the score of a new full review as well as an existing full review does. In essence, this is the number of micro reviewers needed to predict the information gained from the score of a single full reviewer,

\begin{equation}
    k^* = \frac{r_{FF}^2\,(1-\rho)}{r_1^2 - \rho\, r_{FF}^2},
\end{equation}

This value is finite (and correspondingly, some number of micro reviewers are able to provide enough information to replace a full reviewer) if, and only if, the total information from the abstract $\nicefrac{r_1}{\sqrt{\rho}}$ is larger than the correlation between two full reviews.

\subsection{Gain from Additional Reviewers}

The Spearman-Brown model is designed to measure the impact of new signals -- the effect of more reviews, in this case. 
For each micro review question, we can calculate how much additional information we would get about the expected value of a full reviewer quality score from additional micro reviews.

\begin{table}[tbp]
    \centering
    \begin{tabular}{@{}lcccc@{}}
\toprule
\textbf{Question} & $\rho$ & $r_1$ & $\nicefrac{r_1}{\sqrt{\rho}}$ & $k^*$ \\
\midrule
FR Prediction & $0.12$ & $0.13$ & $0.37$ & $1.1$ \\
Methods & $0.11$ & $0.09$ & $0.28$ & $2.3$ \\
Quality & $0.06$ & $0.07$ & $0.29$ & $4.0$ \\
MR Prediction & $0.10$ & $0.06$ & $0.19$ & $7.6$ \\
Strength & $0.16$ & $0.07$ & $0.17$ & $8.2$ \\
Interest & $0.06$ & $0.04$ & $0.16$ & $35.8$ \\
Motivation & $0.06$ & $0.01$ & $0.02$ & $\infty$ \\
Ability to Review & $0.13$ & $0.03$ & $0.09$ & $\infty$ \\
\bottomrule
\end{tabular}
    \caption{Spearman-Brown parameters for each micro review question. Unsurprisingly (based on our prior results), \textit{FR Prediction} is most informative about full review scores: only $k^* = 1.1$ micro reviews are needed to provide as much signal about full review score as does a single full review. While \textit{Interest} scores predicted decisions well, they provide much less information about full review scores ($k^* = 35.8$).}
    \label{tab:additional_reviewer_gain}
\end{table}

In \Cref{tab:additional_reviewer_gain} we show these results. $\rho$ is the Pearson correlation between each pair of micro reviews on a paper, averaged over all papers; $r_1$ is the Pearson correlation between one micro review and one full review; and, $k^*$ is the total number of reviewers needed to provide as much information about full review score as a single full reviewer.
The Pearson correlation between two full reviews is moderate with $r_{FF} = 0.13$; this explains why some micro review questions are nearly as informative about score as a full review. 

These results are somewhat surprising and we emphasize that our relatively small sample size may result in greater noise. With additional full reviews $r_{FF}$ may be higher, which would increase $k^*$ for all micro review questions. We also note that full reviews provide much more information than a quality score. While large scale conferences consisting of many thousands of submissions may be able to make some decisions based primarily on score, organizers at small venues such as GAIW typically consider all information about all papers while making decisions -- including the review text itself which helps organizers to contextualize and normalize scores (e.g., a review with a middling score might have review text suggesting a more favourable view).

\subsection{Time Efficiency of Micro Reviews}

This model also allows us to identify the additional information about full reviewer score provided by some fixed number of micro reviews. Given an estimate of the time required to write a micro review and time taken to write a full review we can compare different allocations of reviewer time between full and micro reviews.

\begin{table}[tbp]
    \centering
\begin{tabular}{@{}lcccc@{}}
\toprule
 & \multicolumn{2}{c}{\textbf{Micro Reviews}} & \multicolumn{2}{c}{\textbf{Full Reviews}} \\
\cmidrule(lr){2-5}
\textbf{Budget} & \textbf{$k$} & $r_k$ & \textbf{$k$} & $r_k$ \\
\midrule
0.5\,h & 6 & $0.25$ & 0 & -- \\
1\,h & 12 & $0.29$ & 1 & $0.13$ \\
2\,h & 24 & $0.32$ & 2 & $0.17$ \\
\bottomrule
\end{tabular}
    \caption{The expected correlation with an additional full reviewer for a hypothetical time budget allocated to micro reviews and to full reviews. Micro review data is based on the \textit{FR Prediction} question. The table extrapolates an answer to, ``with $k$ reviews of a given type, what will be the correlation between the average score of existing reviews and the score of a new full review?''}
    \label{tab:reviewer_time_budget}
\end{table}

We \textit{generously} estimate that a full reviewer might complete one review in one hour. Based on \Cref{sec:mr_time} we estimate a micro review taking five minutes. Using these values, $\Cref{tab:reviewer_time_budget}$ shows that micro reviews have the potential to provide substantially more information about quality score than full reviews in a given time budget. We again highlight the small scale and noisy nature of the review data we use -- these results highlight the \textit{possible} impact of using micro reviews to more effectively allocate limited reviewer time.

\section{Related Work}
\label{sec:relatedwork}

\textit{Conference Review Procedures}
Concerns around the scale and reliability of mass academic peer review have been widely studied in the past, with particular focus on incentivizing honest reviews and reducing strategic behaviour \cite{ragone2013peer, shah2018design, neuripsconsistency2021, sun2022does,aziz2019strategyproof}. Generative AI systems have added significant additional pressure to the peer review system \cite{liang2024monitoring}, many recent computer science conferences have trialled procedures aimed at utilizing language models for review generation\footnote{AAAI 2025 and AAAI 2026 had AI Reviews, NeurIPS 2026 is running an AI Review experiment: \href{https://neurips.cc/Conferences/2026/ai-reviewing-experiment}{neurips.cc/Conferences/2026/ai-reviewing-experiment}. ICML 2026 also had a track which allowed reviewers to make use of language models: \href{https://icml.cc/Conferences/2026/LLM-Policy}{icml.cc/Conferences/2026/LLM-Policy}.}. One consistent theme is the need to more effectively use the limited pool of qualified reviewers, which has led to the use of two-stage reviewing \cite{leytonbrownmatchingtwostage24,fairstein2026analyzing}, where an initial limited phase of reviewing is used to identify the weakest and strongest papers so that second, complete stage of reviews can be focused on papers that require additional attention. The exact details of two stage review procedures vary, but typically review formats are near-identical in each stage. Other approaches include requiring those who submit papers to also review, motivating the setting of peer selection \cite{lyon2026peerbts,lev2024impartial,olckers2024manipulation}. The micro review experiment explores a new system by changing both the data given to reviewers, and the review form itself, between the micro and full review phases.

\textit{Learning from Weak Signals}
This idea of asking many different reviewers for a small amount of feedback is directly inspired by findings in social choice and machine learning. The Condorcet Jury Theorem \cite{condorcet1785essai,young1988condorcet} and machine learning theories of weak learners \cite{schapire1990strength} suggest that collecting even only mildly informative opinions from many reviewers may provide useful information about papers.
More recent work continues to show that principled aggregation of paper review scores can result in stronger alignment with proxies of ground truth \cite{mclennan1998consequences, abramowitz2022reviews}. Much of this work suggests that maximizing the number of reviewers/voters is key to making high quality decisions. 
The Spearman-Brown formula \cite{spearman1910correlation,brown1910some} captures a measure of information contained in some item (e.g., a paper) by comparing raters (reviewers) who provide correlated ratings based on some shared information, such as a paper abstract. \citet{shrout1979intraclass} discuss how to use the Spearman-Brown formula to measure the reliability of raters, in a context similar to peer review. We use these ideas to compare the information provided by micro reviewers with that provided by a full reviewer.

\textit{Paper Bidding}
We find less work which studies alternatives to the bidding procedure itself. Multiple analyses have found that collusion among reviewers can significantly affect paper assignments and review scores \cite{shah2022challenges,vijaykumar2020potential,littman2021collusion}.
There has also been work on modifying the ordering of how papers are presented to encourage bidding on papers that have very few bids \cite{DBLP:conf/atal/RozencweigMMA23,DBLP:conf/aaai/MeirLLMK21,fiez2020super}. While detecting collusion simply by analyzing bid data is largely not feasible using current bid data formats \cite{jecmen2024detection} existing work has attempted to design paper assignment algorithms which are robust to manipulation among bidding scores \cite{wu2021making}.

\section{Conclusions and Next Steps}
\label{sec:conclusion}

This paper discusses a novel form of review aimed at improving the efficiency of a review process by replacing traditional bidding with a first phase of ``micro'' reviews based solely on a paper's structured abstract. As they are based on relatively little information, micro reviews are much more time-efficient to produce than a single full review. We analyze an experiment using micro reviews at a recent workshop and find that the micro review questions are effective at providing information about the quality reported by full reviews.

We propose a formal model of micro reviews which uses the Spearman-Brown prediction formula to estimate the number of micro reviewers that provide as much information as full reviewers. This shows that, on our experimental data, less than two micro reviewers are able to effectively provide as much information about the quality score given by a full review as would another single full review (\textbf{RQ1}). When papers are split into groups based on whether full reviewers deemed the abstract an accurate representation of the paper, micro reviews were slightly less correlated with full review scores (\textbf{RQ2}). A survey sent to authors and reviewers suggests that while authors are ambivalent, full reviewers felt they benefitted from having micro reviews guide their attention during reviewing (\textbf{RQ3}). We now discuss our suggestions for updating micro review procedures in the future based on our analysis here (\textbf{RQ4}):

\begin{enumerate}
    \item \textbf{Micro Review Form} Only a small number of questions on the micro review form appeared to be correlated with full review scores or decisions. We suggest future micro review procedures include only three numeric questions: \textit{Personal Interest}, \textit{Predicted Score of a Full Reviewer}, and \textit{Ability to Review}. Micro reviews should retain the current text form asking for comments which are shown to full reviewers.
    \item \textbf{Structured Abstracts} Survey responses expressed a positive impression of structured abstracts. These provide a common grounding for abstracts and should remain.
    \item \textbf{Additional Reviewers} Micro reviewers were able to complete their reviews quite quickly. Our model suggests that additional micro reviews on each paper would improve data quality. While more expensive in reviewer time, having three full reviewers on each paper would allow for a stronger measurement of correlation between micro and full reviewers, strengthening future analyses.
\end{enumerate}

\subsection{Practical Considerations for Paper Review}

Many practical considerations go into designing peer review processes, particularly focused on preventing collusion to artificially inflate the scores of papers \cite{littman2021collusion}. More recently, much focus has also been placed on the use (or prevention) of language models as replacements for human reviewers \cite{wu2026can}. In addition to interaction with these ongoing issues, micro reviews also introduce new opportunities for assignment of full reviewers and changes to other aspects of peer review. We briefly discuss how an adjusted micro review procedure could benefit other areas of peer review.

\textit{Selective Allocation of Reviewer Time.} 
Micro reviews may be highly correlated on some papers. On such papers there is a strong chance that full reviewers would also be correlated, or would find that the abstract was quite misleading, and many full reviewers may not be necessary. On papers where micro reviewers disagree, having a large number of full reviewers may lead to improved decision-making ability. Micro reviews enable a robust and principled measure of second-stage reviewer allocation and provide more points of data than current two-stage reviewing processes.

\textit{Collusion Rings and Strategic Bidding.}
At the simplest level, micro reviews do not necessitate a change in anti-collusion procedures. Organizers have access to the same data and tools as in a typical workflow. However, micro reviews provide data beyond the interest level of each bidder. This opens new avenues for detecting irregularities among bidders which may assist in identification of collusion rings or other poor reviewer behaviour. For instance, a micro reviewer who uniformly expresses the same response to all micro review questions is likely engaging poorly with the procedure. More strategically, a micro reviewer might reverse their opinion upon assignment to a paper in an attempt to strengthen the weight of a positive review by first appearing willing to criticize the paper and expressing an interest in reviewing the paper but poor expectation of quality based on the abstract, then subsequently reporting a strong full paper. While this behaviour may be honest, it provides a flag for organizers to consider their behaviour in more depth and contrast it with other reviewers on the same paper.

\textit{Use of AI for Peer Review.}
We imagine two ways in which language models could interact with micro reviews should conference organizers be eager to openly utilize them in the review process. In order to enforce a standardized abstract format and minimize effects of writing quality a language model could replace the structured abstract format upon which micro reviewers base their reviews. Similar features already exist on several websites (e.g., the ``TLDR'' feature on Semantic Scholar, or \href{https://arxivtldr.org}{arxivtldr.org}). As authors and reviewers were broadly supportive of the structured abstract format we do not directly recommend this but simply note the possibility.

Alternatively, should organizers wish to drastically reduce human effort required for peer review, micro reviews could be seen as inputs to a language model which provides the sole full review. In this case, micro reviewers would comment on what results the paper must have in order to be of high quality, the methods appropriate for use, and provide some qualitative comments about what would make the paper worth accepting. Using these micro reviews a language model could then fully replace human full reviewers.

While AI could be used to generate micro reviews themselves, the core advantage of micro reviews is the solicitation of  a pluralistic sample of diverse opinions on paper relevance and potential. A single language model, or even several models, may not be able to fully capture the diversity of a multitude of humans, and such models are likely less capable than human micro reviewers at gauging whether work is interesting to a particular community (as the humans themselves are drawn from the community in question).

\textit{Scaling to Large Venues.}
This experiment was small in scale and the GAIW workshop encompasses only a small number of research topics. In scaling to a venue with hundreds or thousands of submissions across several research communities care must be given around assignment and interpretation of micro reviews. A random assignment of micro reviews to reviewers may result in most micro reviews being performed by reviewers unfamiliar with the work. As venue size and number of disciplines present grows this becomes more likely. Instead of a purely randomized assignment, a partially randomized assignment which takes into account high-level research topics (e.g., machine learning) rather than narrow topics (e.g., continual learning) may provide a balance between collecting micro reviews from those with expertise and those with a broad view of the field as a whole. Subsequent assignment of full reviews can result in assignment to those who provided a micro review or other reviews, just as current bidding procedures may result in assigning papers not bid upon.

%% file: appendices/appendix_main.tex
\clearpage

\section{Complete Forms}
\label{appendix:microreview_form}

\subsection{Structured Abstract Form}

Each submission had to follow a strict structured abstract format. This was enforced on OpenReview by using a different field for each abstract section. Each section was limited to $500$ characters and had the following text descriptions.

\begin{enumerate}
    \item \textbf{Background}: Briefly describe the motivation for the presented work. The background should explain why the problem studied by the paper is worth attention.
    \item \textbf{Objectives/Research Questions}: Briefly discuss what specific questions around the described problem are being addressed by this work.
    \item \textbf{Methods}: Briefly describe the research methodology used in the paper: what kinds of theoretical results, simulation procedures, etc.
    \item \textbf{Results}: How have the methods informed about the described objectives?
    \item \textbf{Conclusions}: Briefly describe at a high level what can be taken from this paper.
\end{enumerate}

\subsection{Micro Review Form}

\input{appendices/microreview_form}

\clearpage

\subsection{Full Review Form}

Due to limitations around the OpenReview platform the full review form was presented as an extension of the micro review form. As a result, review authors had the opportunity change their micro review for a paper while adding their full review. The micro review data we use in our analysis was collected by the GAIW organizers before the full review phase began and reflects the micro reviews before any reviewer had access to full papers. We find only a small number of full reviewers updated their micro review responses during the full review phase.

\input{appendices/full_review_form}

\subsection{Post-Review Survey}

\Cref{tab:survey_overview} shows the questions on the survey sent to authors and reviewers and a basic overview of the responses.

\input{appendices/survey_table}

\section{Additional Analysis Plots}
\label{appendix:additional_plots}

\begin{figure*}[tbp]
    \centering
    \includegraphics[width=\linewidth]{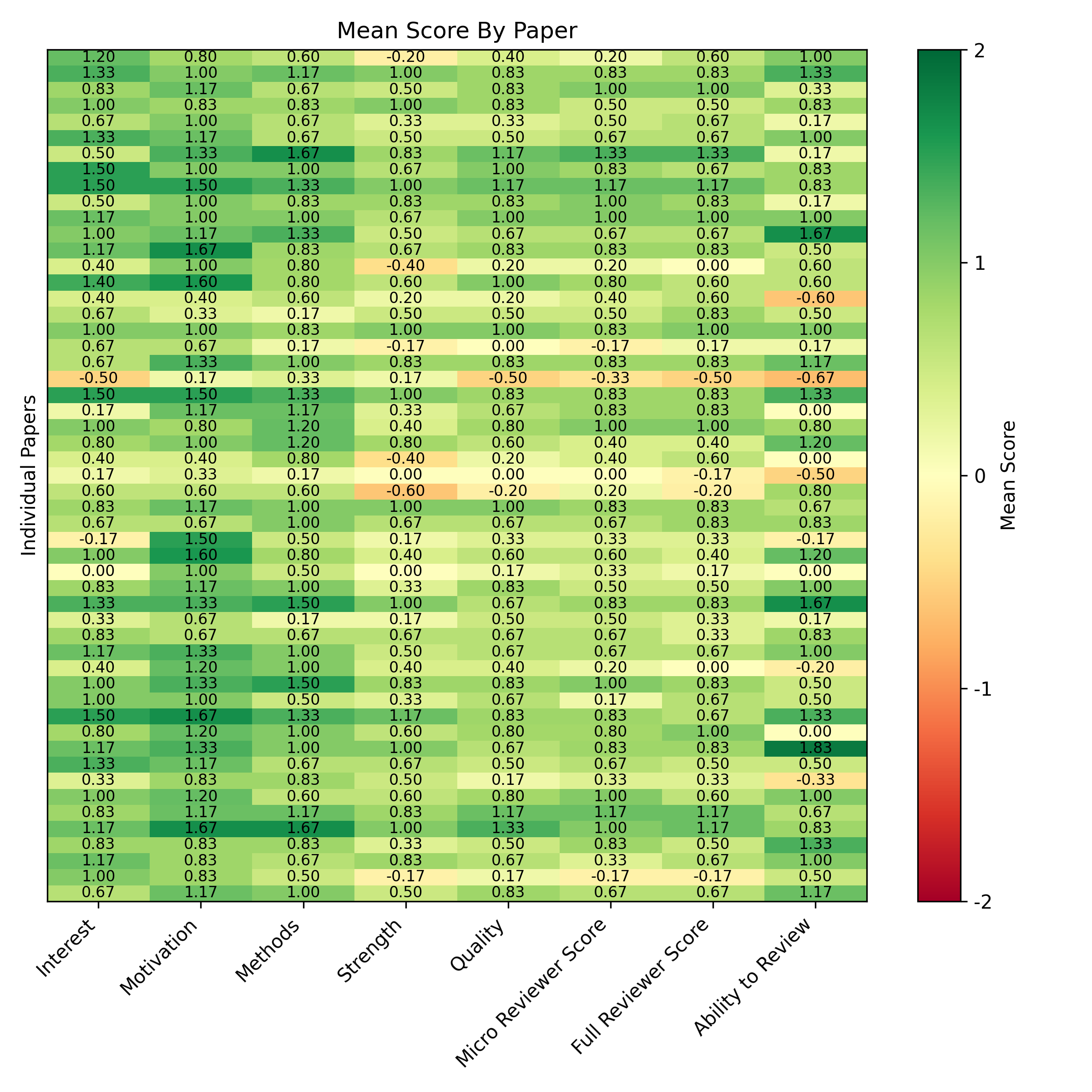}
    \caption{Mean score for each micro review question across each individual paper.}
    \label{fig:score_by_paper}
\end{figure*}

\begin{figure*}[tbp]
    \centering
    \includegraphics[width=\linewidth]{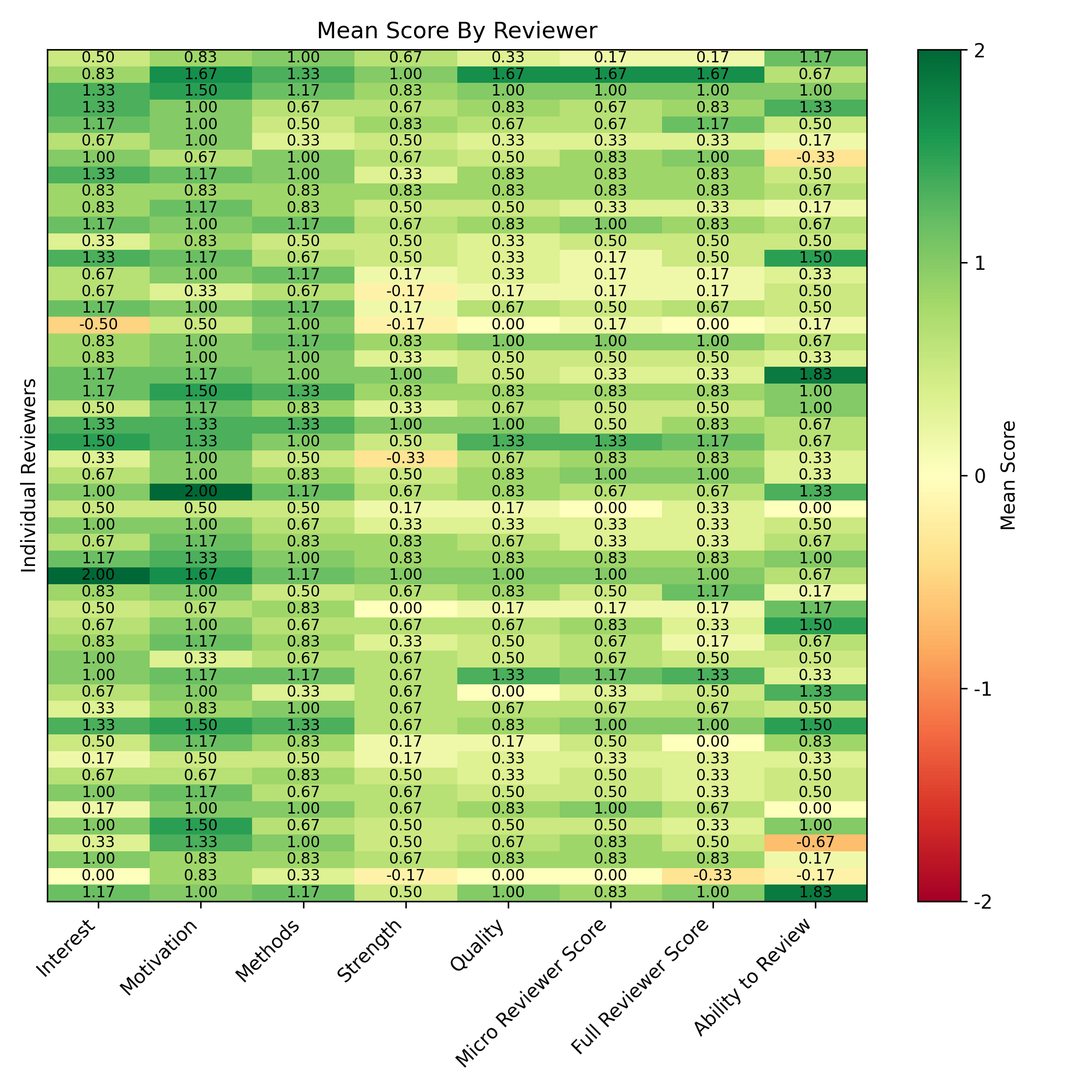}
    \caption{Mean score for each micro review question from each reviewer, across all of their micro reviews.}
    \label{fig:score_by_reviewer}
\end{figure*}

%% file: appendices/microreview_form.tex

\noindent\textbf{Q1: Interest}\\
\textit{Would a talk on this paper make you more interested in attending the workshop?}

\noindent\begin{tabular}{cl}
  $\bigcirc$ & 2: Strong Yes \\
  $\bigcirc$ & 1: Yes \\
  $\bigcirc$ & 0: Unsure / Neutral \\
  $\bigcirc$ & $-$1: No \\
  $\bigcirc$ & $-$2: Strong No \\
\end{tabular}

\medskip

\noindent\textbf{Q2: Motivation}\\
\textit{Does the abstract clearly identify research questions worth answering?}

\noindent\begin{tabular}{cl}
  $\bigcirc$ & 2: Strong Yes \\
  $\bigcirc$ & 1: Yes \\
  $\bigcirc$ & 0: Unsure / Neutral \\
  $\bigcirc$ & $-$1: No \\
  $\bigcirc$ & $-$2: Strong No \\
\end{tabular}

\medskip

\noindent\textbf{Q3: Methods}\\
\textit{Do the described methods appear suitable for answering the research questions?}

\noindent\begin{tabular}{cl}
  $\bigcirc$ & 2: Strong Yes \\
  $\bigcirc$ & 1: Yes \\
  $\bigcirc$ & 0: Unsure / Neutral \\
  $\bigcirc$ & $-$1: No \\
  $\bigcirc$ & $-$2: Strong No \\
\end{tabular}

\medskip

\noindent\textbf{Q4: Strength Score}\\
\textit{Are the described results likely to significantly impact the field?}

\noindent\begin{tabular}{cl}
  $\bigcirc$ & 2: Strong Yes \\
  $\bigcirc$ & 1: Yes \\
  $\bigcirc$ & 0: Unsure / Neutral \\
  $\bigcirc$ & $-$1: No \\
  $\bigcirc$ & $-$2: Strong No \\
\end{tabular}

\medskip

\noindent\textbf{Q5: Quality Score}\\
\textit{What overall score would you give this paper assuming the abstract to be completely accurate? Take into account factors such as relevance, clarity, motivation, approach, and results.}

\noindent\begin{tabular}{cl}
  $\bigcirc$ & 2: Far Above Average \\
  $\bigcirc$ & 1: Above Average \\
  $\bigcirc$ & 0: Average \\
  $\bigcirc$ & $-$1: Below Average \\
  $\bigcirc$ & $-$2: Far Below Average \\
\end{tabular}


\noindent\textbf{Q6: Score of Other Micro-Reviewers}\\
\textit{What overall score do you expect micro-reviews to assign this abstract?}

\noindent\begin{tabular}{cl}
  $\bigcirc$ & 2: Far Above Average \\
  $\bigcirc$ & 1: Above Average \\
  $\bigcirc$ & 0: Average \\
  $\bigcirc$ & $-$1: Below Average \\
  $\bigcirc$ & $-$2: Far Below Average \\
\end{tabular}

\medskip

\noindent\textbf{Q7: Score of Full Reviewers}\\
\textit{What overall score do you expect full reviewers to assign to this paper?}

\noindent\begin{tabular}{cl}
  $\bigcirc$ & 2: Far Above Average \\
  $\bigcirc$ & 1: Above Average \\
  $\bigcirc$ & 0: Average \\
  $\bigcirc$ & $-$1: Below Average \\
  $\bigcirc$ & $-$2: Far Below Average \\
\end{tabular}

\medskip

\noindent\textbf{Q8: Ability to Review}\\
\textit{Do you feel qualified to provide a full review of this paper? We will attempt to match reviewers with papers they feel qualified to review but cannot make guarantees.}

\noindent\begin{tabular}{cl}
  $\bigcirc$ & 2: Strong Yes \\
  $\bigcirc$ & 1: Yes \\
  $\bigcirc$ & 0: Unsure / Neutral \\
  $\bigcirc$ & $-$1: No \\
  $\bigcirc$ & $-$2: Strong No \\
\end{tabular}

\medskip

\noindent\textbf{Q9: Notes for Full Reviewer}\\
\textit{What specific claim(s) are most important? These may be used to guide the attention of full reviewers. Please provide one to two claims which the paper must support and at most one to two sentences per claim, describing only the claim itself.}

\medskip
\noindent\begin{tabular}{|p{0.85\columnwidth}|}
  \hline
  \vspace{3cm} {\textcolor{gray}{(limit of 1000 characters)}} \\
  \hline
\end{tabular}


%% file: appendices/full_review_form.tex

\noindent\textbf{Q10: Full Review}\\
\textit{Please provide a full review of this paper. Comment on the merits of the paper as relevant to a workshop presentation. You are encouraged, but not obligated, to use the microreview comments for guiding your attention and in structuring your review.}

\medskip
\noindent\begin{tabular}{|p{0.85\columnwidth}|}
  \hline
  \vspace{2cm} {\textcolor{gray}{(limit of 10000 characters)}} \\
  \hline
\end{tabular}

\medskip

\noindent\textbf{Q11: Full Review Score}\\
\textit{What overall quality score would you give this paper?}

\noindent\begin{tabular}{cl}
  $\bigcirc$ & 2: Far Above Average \\
  $\bigcirc$ & 1: Above Average \\
  $\bigcirc$ & 0: Average \\
  $\bigcirc$ & $-$1: Below Average \\
  $\bigcirc$ & $-$2: Far Below Average \\
\end{tabular}

\medskip

\noindent\textbf{Q12: Abstract Accuracy}\\
\textit{Does the abstract accurately represent the paper as a whole? (to the extent possible in the space allowed)}

\noindent\begin{tabular}{cl}
  $\bigcirc$ & 2: Strong Yes \\
  $\bigcirc$ & 1: Yes \\
  $\bigcirc$ & 0: Unsure / Neutral \\
  $\bigcirc$ & $-$1: No \\
  $\bigcirc$ & $-$2: Strong No \\
\end{tabular}


%% file: appendices/survey_table.tex
\begin{table*}[tbp]
\centering
\begin{tabular}{@{}p{10cm}cc@{}}
\toprule
\multicolumn{1}{c}{\textbf{Question}}                                                                                 & \textbf{Response Type} & \textbf{Responses} \\ \midrule
Q1. Did you submit micro-reviews at GAIW 2026?                                                                        & Yes / No               & 16 Yes, 4 No       \\
Q2. Did you submit full reviews to GAIW 2026?                                                                         & Yes / No               & 16 Yes, 4 No       \\
Q3. Did you submit a paper to GAIW 2026?                                                                              & Yes / No               & 8 Yes, 12 No       \\
Q4. As a full reviewer, did you find the micro-reviews contained helpful information when preparing your full review? & Numeric; -2 to 2.      & Mean: 0.31         \\
Q5. As an author, did you find the micro-reviews contained helpful feedback for your paper?                           & Numeric; -2 to 2.      & Mean: 0.0            \\
Q6. Do you feel that traditional paper bidding could be improved by the use of micro-reviews?                         & Numeric; -2 to 2.      & Mean: 0.79         \\
Q7. What was your overall impression of the micro-review process as an author?                                        & Text                   & 5 responses        \\
Q8. What was your overall impression of the micro-review process as a reviewer?                                       & Text                   & 13 responses       \\
Q9. Do you have any additional thoughts or comments on the GAIW review/submission process?                            & Text                   & 7 responses        \\ \bottomrule
\end{tabular}
\caption{Overview of questions on survey sent to authors and reviewers after the reviews and decisions were released to authors.}
\label{tab:survey_overview}
\end{table*}